%% file: paper.tex
\pdfoutput=1
\documentclass[acmtog, nonacm]{acmart}

\AtBeginDocument{%
  \providecommand\BibTeX{{%
    \normalfont B\kern-0.5em{\scshape i\kern-0.25em b}\kern-0.8em\TeX}}}

\setcopyright{none}

\begin{document}

\title{Inferred Shading: GPU-Guided Neural Rendering}

\author{Mrutunjayya Mrutunjayya}
\affiliation{\institution{Intel Labs}\city{Hillsboro}\state{Oregon}\country{USA}}
\author{Selvakumar Panneer}
\affiliation{\institution{Intel Labs}\city{Hillsboro}\state{Oregon}\country{USA}}
\author{Carl S. Marshall}
\affiliation{\institution{Intel Labs}\city{Hillsboro}\state{Oregon}\country{USA}}
\author{Honnesh Rohmetra}
\affiliation{\institution{Intel Labs}\city{Bengaluru}\country{India}}
\authorsaddresses{}

\makeatletter
\def\@mkauthors{\begingroup\hsize=\textwidth
  \global\setbox\mktitle@bx=\vbox{\noindent\unvbox\mktitle@bx\par\medskip
    \noindent{\Large\sffamily Mrutunjayya Mrutunjayya\textsuperscript{1}\quad
      Selvakumar Panneer\textsuperscript{1}\quad
      Carl S. Marshall\textsuperscript{1}\quad
      Honnesh Rohmetra\textsuperscript{2}}\par\smallskip
    \noindent{\normalsize\textsuperscript{1}Intel Labs, Hillsboro, Oregon, USA\quad
      \textsuperscript{2}Intel Labs, Bengaluru, India}\par\medskip}%
  \endgroup}
\makeatother

\renewcommand{\shortauthors}{Mrutunjayya and Panneer, et al.}



\begin{teaserfigure}
  \includegraphics[width=\textwidth] {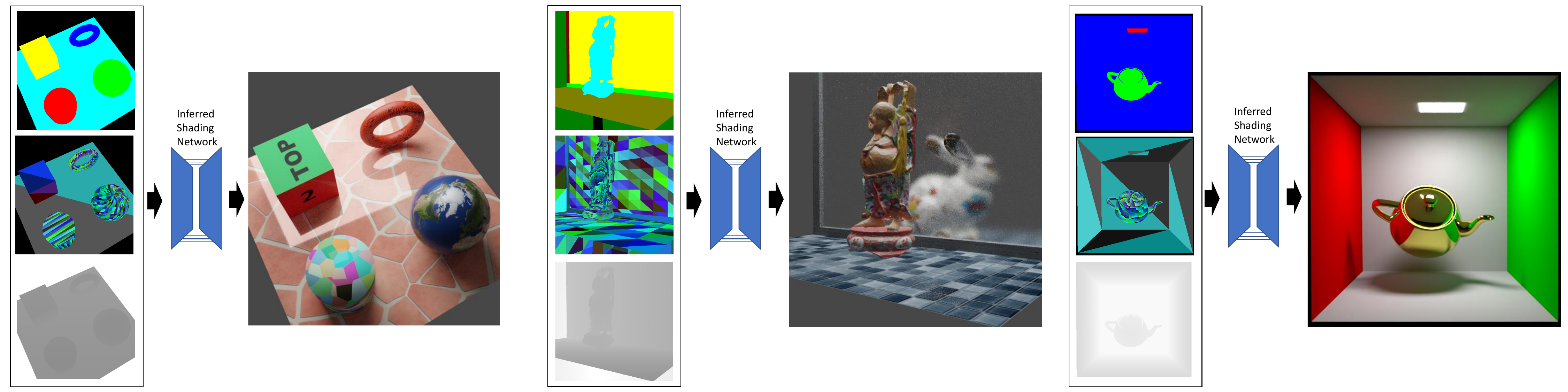}
  \caption{We present a neural rendering approach that leverages the hierarchical semantic information from the GPU to perform complex texturing and lighting using a trained neural network. Our approach generates ray-tracing-level quality output, including complex lighting such as transparency and refraction, using rasterization-based input buffers.}
  \Description{}
  \label{fig:teaser}
\end{teaserfigure}

\input{abstract}
\maketitle
\input{intro}

\input{related}

\input{method}
\input{experiments}

\section{Conclusion and Future work}

We present a novel method called Inferred Shading, a neural rendering approach that takes advantage of intermediate buffers of the traditional graphics pipeline, such as visibility buffers, to perform complex tasks like texturing and lighting. Using primitive, object, and instance IDs allows our network to learn the hierarchy of light and texture data at the scene, object, and primitive level.  We have extended our network to allow dynamic lighting and user-directed camera views, along with support for symmetric object rotation. Our experiments highlight that our network can learn, in static scenes, the complexity of lighting effects like reflections and refractions.  Our network can also learn arbitrary rotation and transformations of objects in a scene. An important aspect of our approach is that we do not require complex G-buffer information to perform texturing and lighting.  We measured speedups of around 200x when comparing the inference cost of \textit{Inferred Shading} with that of a path tracer on the same scene, while maintaining high quality.

In future work, we would like to extend our network to learn and render reflections and refractions from dynamic objects.  We would also like to enhance our network to support multiple light sources, sparser sets of multi-view images representing the scene, and more complex light transport scenarios.  We believe that our \textit{Inferred Shading} network design and dataset generation methods will open the door to closer integration with existing graphics pipelines, allowing fixed rendering time for complex rendering and seamless integration with traditional graphics methods like ray-tracing and rasterization. 

\bibliographystyle{ACM-Reference-Format}
\bibliography{references}


\appendix

\end{document}

%% file: abstract.tex
\begin{abstract}

Photorealism in interactive rendering is a challenging problem due to the significant compute and memory requirements of scene texturing and lighting. We present \textit{Inferred Shading}, a technique for learning the complexity of texturing and dynamic lighting of a 3D scene. Our method maximizes the use of fixed-function logic in the GPU to rasterize the scene and leverages hierarchical information, such as the object IDs and primitive IDs generated by the GPU, as input to a neural network that performs both scene texturing and lighting at a fixed compute cost. We developed a novel workflow that allows seamless scene migration between content authoring tools and interactive rendering engines and simplifies training data acquisition. Our technique accepts lighting and camera parameters as input to produce novel views and lighting of a scene. We use fast rasterized visibility buffers as input to our network to synthesize a high-quality ray-traced scene, significantly reducing overall scene rendering time. We show that our method can infer complex shading effects with over 200x performance improvement compared to a traditional ray tracing approach. \textit{Inferred Shading} is an evolution of today's graphics pipeline that uses the power of AI to bring to real-time rendering engines a level of photorealism that is currently only possible with offline rendering in content authoring tools.
 
\end{abstract}

%% file: intro.tex
\section{Introduction}

Real-time rendering performance depends on scene complexity, such as the complexity of the 3D models, texturing effects, and the various types of lighting used in the scene. The GPU has evolved from a fixed-function ASIC to a fully programmable pipeline with fixed-function logic for rasterization, geometry enhancements such as tessellation \cite{li2010method}, texture sampling, recently added ray tracing \cite{gunther2007realtime} logic, and deep learning acceleration. The steep increase in display resolution from 2K to 4K and now 8K, along with the demand for frame rates of up to 360\,Hz in interactive gaming applications, has forced game engines to sacrifice quality for throughput to meet the minimum gaming experience. Immersive devices such as virtual reality and mixed reality headsets require much higher quality and high throughput with low latency (display lag) after user actions. Over the last few decades, game engines have adopted several rendering techniques to reduce render time as scene complexity increases. For example, deferred shading \cite{lauritzen2010deferred} decoupled the rendering of scene geometry from lighting, which allowed rendering engines to use many lights in a scene to improve visual quality without impacting performance. However, this technique also introduced additional overhead, such as extra GPU memory reads and writes to manage the geometry buffer (G-buffer). Game engines have also used screen-space shading effects such as screen-space reflections \cite{macedo2018fast} to mimic photorealism. In recent years, the introduction of ray tracing accelerators in the GPU has been shown to improve visual quality.

The introduction of Physically Based Rendering (PBR) \cite{pharr2016physically} also greatly improved the texturing workflow, bringing photorealism by simulating how light interacts with real-life materials. This technique also standardized the texturing workflow between 3D modeling software and 3D rendering engines, thus eliminating additional steps involved in creating materials for the rendering engine. While PBR greatly improved photorealism, it still requires a series of PBR textures for each 3D model (e.g., diffuse, metallic, roughness, ambient occlusion, and normal maps) and additional shader passes to perform texturing and lighting.

The introduction of deep learning accelerators in the GPU is helping to improve throughput in real-time rendering pipelines. We have seen several applications of deep learning, ranging from augmentation of the final rendered image in DLSS 2.0 \cite{DLSS20} to replacement of the full 3D pipeline using a Generative Query Network (GQN) \cite{Eslami2018}. DLSS 2.0 \cite{DLSS20} optimizes throughput through neural supersampling, whereas the technique used in \cite{Eslami2018} predicts future frames by learning the full synthesis of a scene from many camera viewpoints. Our method learns the complexity of texturing and lighting and can be used in combination with the 3D pipeline of modern GPUs. Texturing and lighting objects in a scene takes longer as scene complexity increases, whereas our neural-network-based approach performs texturing and lighting at a fixed compute cost and generates photorealistic output. By using AI within the graphics pipeline, we are able to leverage key hierarchical information, such as object IDs, instance IDs, and primitive IDs captured at the rasterization stage, as input to our network for both texturing and lighting the scene. \textit{Inferred Shading} brings ray-tracing-level quality using the rasterization engine in the GPU. We demonstrate the quality and performance improvements of our approach in several experiments, including real-time lighting, real-time shadows, reflections, and refractions.

\noindent We summarize our contributions below:
\begin{itemize}
\item \textit{Inferred Shading}, which renders photorealistic lighting effects such as reflections and refractions from rasterized visibility input buffers;
\item a hierarchical approach that renders primitive, object, and instance IDs, allowing our network to learn scene-based lighting and texturing at the object level;
\item a data collection approach to map and manipulate photorealistic outputs from offline rendering engines to real-time rasterization engines; and
\item a modified U-Net-based network that takes parameterized dynamic camera and lighting as input.
\end{itemize}

%% file: related.tex
\section{Related Work}
We review recent work in neural rendering and view synthesis, image-synthesis-based techniques, and research in image-based scene relighting that is similar to our inferred shading approach. We highlight many methods in neural rendering; for a more complete recent survey, we refer the reader to \cite{Tewari20}.

\begin{figure*}[htbp!]
\includegraphics[width=\textwidth]{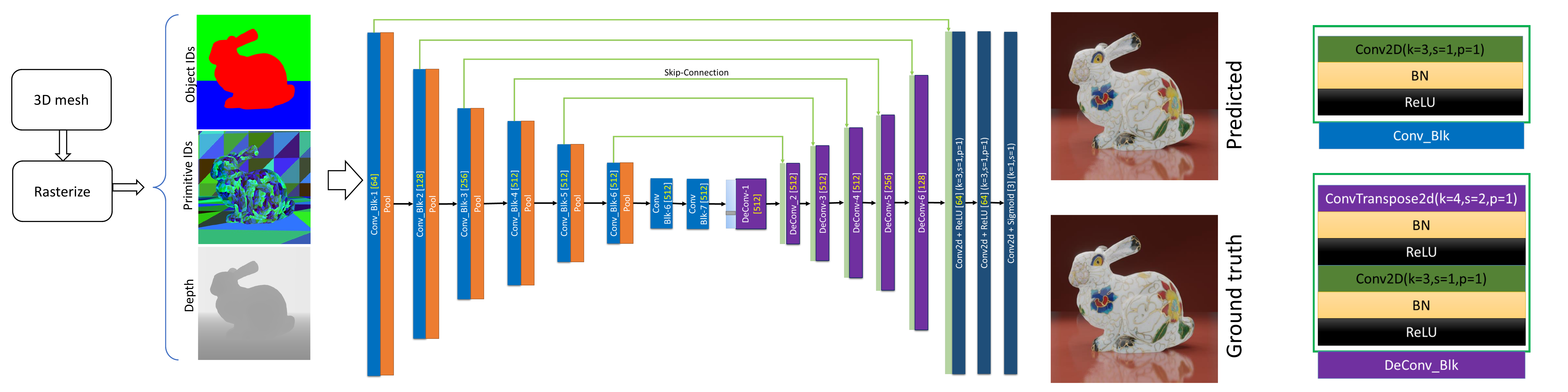}
\caption{Inferred-ShadingNet. The inputs to the network are the object IDs and primitive IDs, along with scene depth (pixel world-space position). The input passes through a series of convolution and deconvolution layers set up in a U-Net structure with skip connections, producing textured output for the target view of the scene.}
\Description{}
\label{fig:flowdiagram}
\end{figure*}

\subsection{Neural-Rendering and View-Synthesis}
In traditional computer graphics, the rendering equation \cite{Kajiya86therendering} is used to compute the radiance in a 3D scene. There are several rendering methods to solve this equation, ranging from ray tracing and photon mapping to radiosity. To increase computational performance for real-time rendering, GPUs have implemented rasterization-based rendering as the primary method for solving the visibility problem. Monte Carlo ray tracing, on the other hand, simulates the physics of light to produce realistic scenes \cite{Whitted80}. We seek to combine the power of the GPU to render input buffers with a neural network that has learned the material, light, and texture properties of scene objects.

Early deep-learning-based neural rendering approaches include \cite{Nalbach16}, which takes deferred shading buffers as input to produce screen-space shading effects such as ambient occlusion and image-based lighting. Our method learns from hierarchical information and parameterized camera and lighting features to overcome many screen-space limitations. \cite{Hermosilla2019} and \cite{Rematas2020} both use 3D models as input to render realistic illumination of a model, but they are unable to render highly detailed textures or achieve real-time rates.

We have seen U-Net style architectures used in many other neural rendering areas like low-sample count reconstruction \cite{Chaitanya17} and neural supersampling \cite{Xiao20}. \cite{Thomas2018} which utilizes g-buffers as input to approximate dynamic global illumination but can be difficult to train and lacks detailed textures with its GAN based model. \cite{Thies2019} learns neural textures of objects to render novel views, but is limited to pre-baked lighting. \cite{Laine2020} is a differentiable rendering approach that takes a singular model approach which inputs geometry  and texturing as tensors to synthesize a model. We use a forward based approach at inference time to infer shading of models and the scene. \cite{Laine2020} is a differentiable rendering approach that takes a singular model approach for neural network frameworks which inputs geometry  and texturing as tensors to synthesize a model.  We use a forward based approach at inference time to infer shading of models and the scene. \cite{Granskog2020} builds upon generative query networks (GQNs) \cite{Eslami2018} which contains an encoder that creates a scene representation from many observations of the scene, and a generator that synthesizes the novel view. \cite{Granskog2020} relies on a computational heavy network that has limited performance and requires creating new observations for any adaptations in geometry, material, and lighting in a scene which will require a new encoding of the neural scene representation.  Our method allows seamless changing of scene objects and lighting parameters.

\subsection{Image synthesis and relighting}
In the field of computer vision, image-to-image translation is an important area of research. Past research, such as pix2pix \cite{pix2pix2017}, generally takes an image as input and utilizes a conditional Generative Adversarial Network (GAN) to generate a different image as output. Applications such as edges-to-images and semantic-maps-to-photorealistic-scenes have shown the inherent efficacy of the method. Further iterations have resulted in higher-resolution outputs (pix2pixHD \cite{wang2018pix2pixHD}), the addition of variational autoencoders to generate different photorealistic outputs from the same semantically segmented input image \cite{park2019SPADE}, and the extension of the work to videos \cite{wang2018vid2vid}. In most cases, the input is a single image acquired or generated through image manipulation tasks. In contrast to these efforts, we are interested in augmenting the 3D graphics pipeline through a novel integration of neural networks within the traditional rendering pipeline. We utilize the auxiliary buffers that can be generated as part of the pipeline, including depth, color, and albedo, which allows us to obtain pixel-precise inputs.

In addition to synthesizing novel views to simulate moving cameras, the lights in a 3D scene can also be dynamic. For a rendered scene to look realistic, it is essential that the synthesized images have proper lighting, including both direct and indirect lighting components. Past work on traditional image relighting includes seminal work on human face relighting \cite{debevec_acquiring_2000}, where images were acquired on a light stage under controlled lighting conditions. More recently, machine learning has been applied to image-based relighting, ranging from single-view image relighting \cite{Meka:2019,zhang2020neural} and relighting from a minimal number of multi-view images with wide baselines \cite{Xu2019} to estimating the geometry of the underlying scene along with cues such as normal maps \cite{PGZED19}. In many of these works, the training images are acquired under controlled lighting conditions, and the neural network synthesizes not only the relit scene but also novel viewpoints.

%% file: method.tex
\section{Method}


Forward shading is a straightforward approach to rendering a scene. It renders a scene through a graphics pipeline that breaks down the objects in the scene into triangles and vertices, which are transformed and split into fragments or pixels. Since computation is performed on every object separately, forward shading is computationally expensive. A further disadvantage of forward shading is that it suffers from overdraw, i.e., fragment shader outputs are overwritten in scenes with high depth complexity and multiple lights.

\begin{figure}[ht]
\centering
\includegraphics[width=0.45\textwidth]{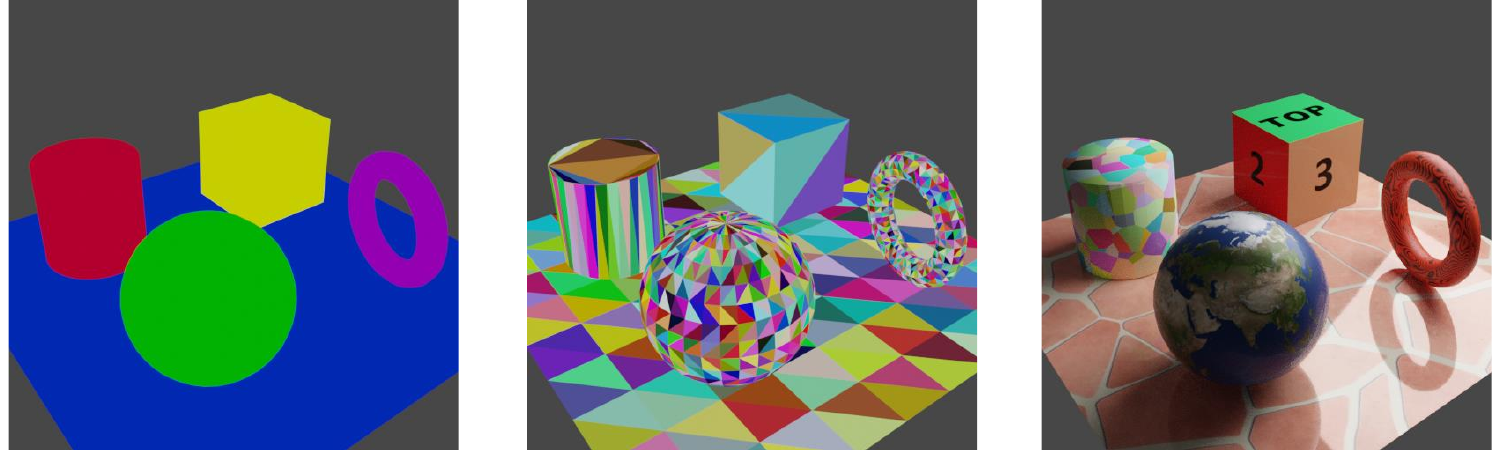}
\caption{Visibility buffer generated through rasterization, showing object IDs, primitive IDs, and the color buffer (left to right).}
\label{fig:visibility_buffer}
\end{figure}

Deferred shading processes a scene in two steps. The first step (geometry pass) computes all geometric information, such as visibility testing and surface properties, and the second step (lighting pass) performs material lighting computations. The G-buffer stores the geometric information of the scene. In comparison to forward shading, deferred shading reduces the overhead of overdraw by discarding fragments that are not visible. However, the overdraw cost is not eliminated, since overdraw still occurs when computing the G-buffers. In addition, the number of G-buffers required adds to memory and bandwidth costs.

Many techniques have been proposed to address memory and bandwidth issues for a given platform and scene. The technique we are interested in here is the visibility buffer \cite{Burns2013Visibility}. In our approach, a geometry pass shader stores a primitive ID (i.e., triangle) and an object ID for each pixel in visibility buffers. Since no texture access is needed, the geometry pass is extremely fast. Figure \ref{fig:visibility_buffer} shows an example visibility buffer. Other scene information, such as positions, normals, colors, and materials, is stored in a global buffer. During the deferred shading pass, the primitive and object IDs are used to fetch the required rendering data from memory. For each pixel, a view ray is intersected with the corresponding triangle, and barycentric coordinates are used to interpolate the triangle's vertex data. Texture gradients are computed for each pixel instead of being interpolated. All of this data is used to compute and apply lighting. The compute-intensive work after obtaining the primitive ID and object ID varies with scene complexity, and anti-aliasing adds further computational cost to the deferred shading approach.

The transformation from the visibility buffer to the shaded frame buffer can be learned by a neural network. One property of neural networks is that they have constant computation/execution time regardless of the complexity of the expected output. In contrast, in graphics rendering and the methods discussed previously, the computation/execution time increases with the complexity of the scene to be rendered. Given this constant execution time, neural networks are an ideal choice for bringing photorealism into the graphics pipeline.

Our method learns the scene using a network that renders a realistic view of the scene \begin{math}S\end{math} for a given rasterized visibility buffer. For a given set of multi-view rasterized visibility buffers \begin{math}R_k\end{math} and corresponding depths \begin{math}D_k\end{math} representing the scene \begin{math}S=\{R_1,D_1;R_2,D_2;......R_k,D_k\}\end{math} we model a function \begin{math}\varphi\end{math}:
\begin{equation}
I_n=\varphi(R_n,D_n;S)
\end{equation}
where \begin{math}I_n\end{math} is the novel rendered view for a novel visibility buffer \begin{math}R_n\end{math} and corresponding depth buffer \begin{math}D_n\end{math}. The network learns lighting and texturing from the target rendered image. \begin{math}\varphi\end{math} is further extended to support a novel light \begin{math}L_n\end{math}:

\begin{equation}
I_n=\varphi(L_n; R_n,D_n;S)
\end{equation}
\newline
Our model learns the correlation between the multi-view visibility buffers representing the scene \begin{math}S\end{math} and the input lighting \begin{math}L_k\end{math} to produce a novel view \begin{math}I_n\end{math} under a novel lighting condition \begin{math}L_n\end{math}.

\subsection{Network Architecture}

\begin{figure}[htbp]
    \centering
    \includegraphics[width=0.45\textwidth]{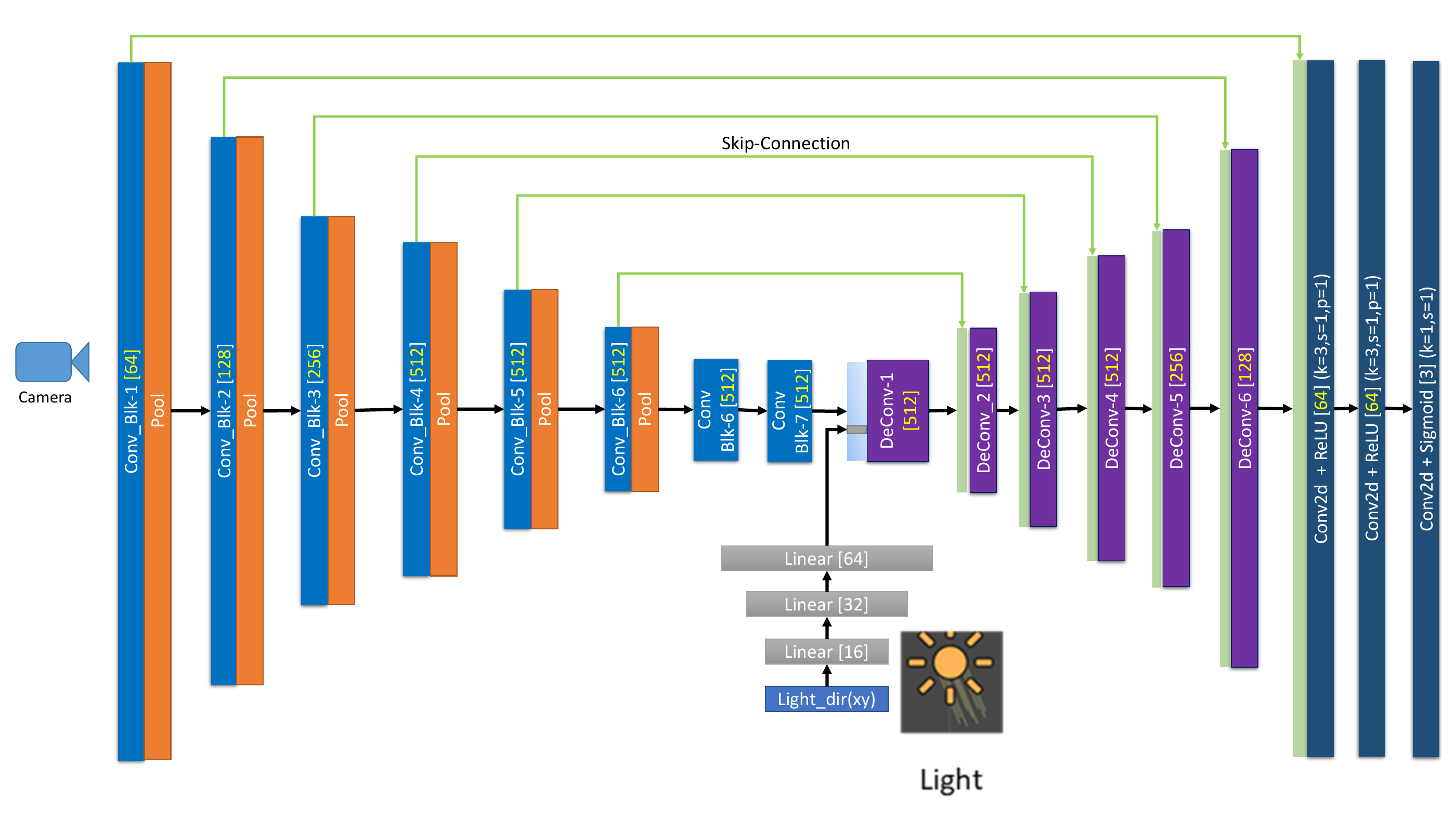}
    \caption{Inferred-ShadingLightNet. The encoder takes as input the camera world-space position, along with the primitive ID, object ID, and world-space position of each pixel. The light x,y position is input to linear layers, whose output is spatially scaled and concatenated with the encoder output.}
    \label{fig:lightnet}
\end{figure}

Figure \ref{fig:lightnet} illustrates our network architecture. We use a U-Net-style encoder-decoder architecture with skip connections. The encoder consists of a series of convolution blocks (Conv\_Blk), each followed by a pooling layer (AvgPool). Each Conv\_Blk consists of a convolution layer followed by batch normalization (BN) and a ReLU activation layer. The convolution layers are set up with Kernel\_size=3, Stride=1, and Padding=1. The first layer of our network does not include BN.

The decoder convolves over the encoder output and upsamples it using deconvolution blocks (DeConv\_Blk). Each DeConv\_Blk consists of a transposed convolution followed by a convolution layer. Both the deconvolution and convolution layers are followed by batch normalization (BN) and a ReLU activation. Skip connections link the convolution layers of the encoder to the deconvolution blocks. The decoder ends with two convolution layers followed by a sigmoid activation to produce the shaded image.

The training loss of our network is given in (3). It is a weighted combination of the pixel-wise L1 error, Structural Similarity (SSIM), and a perceptual loss computed from a pre-trained VGG16 network.

\begin{equation}
loss(I_p,I_t) = \alpha * (1-SSIM) + \beta * L_1 + \gamma * L_{percep}
\end{equation}
\newline
where \begin{math}I_p,I_t\end{math} are the predicted and target images, and \begin{math}L_{percep}\end{math} is the perceptual loss. The relative weights used in our experiments are \begin{math}\alpha=0.9\end{math}, \begin{math}\beta=0.4\end{math}, and \begin{math}\gamma=0.1\end{math}.

We further extend the Inferred-Shading network to support lighting. In this work, the target scene is set up under a directional light. We take an approach similar to that presented in \cite{xu2018deep}. The 2D coordinates of the direction vector from the origin of the scene to the position of the directional light are used as input to the Inferred-ShadingLightNet network. In addition to the inputs of Inferred-ShadingNet, the lighting network takes the camera world-space position as input. The camera world-space position is spatially duplicated across the input resolution, i.e., each input pixel represents the camera position. Figure \ref{fig:lightnet} shows our approach to providing lighting information to Inferred-ShadingNet. The target light coordinates are passed through three fully connected linear layers, each followed by a \textit{Tanh} activation. The output of the final linear layer (64 features) is spatially replicated, concatenated with the encoder output, and passed to the decoder. Inferred-ShadingLightNet learns the correlation between the given light direction, the visibility buffer, and the target texture. We train our network with a learning rate of 0.0005 using the Adam optimizer with default values of \begin{math}\beta_{1}\end{math} = 0.9, \begin{math}\beta_{2}\end{math} = 0.999, and \begin{math}\epsilon\end{math} = 1 \begin{math}\cdot e^{-8}\end{math}.

%% file: experiments.tex
\section{Experiments and Results}


\subsection{Generating the Dataset}

In a game development workflow, the software and toolkits used by content developers and game developers are quite different. The 3D modeling software used by content developers focuses on output quality and uses offline, production-quality rendering engines to create photorealistic scenes, while the real-time rendering engines used by game developers focus on performance and frame rate. To reach our goal of bringing the photorealism offered by offline rendering engines in 3D modeling software to real-time game engines, we developed a two-stage data collection pipeline.

\begin{figure}[!ht]
\centering
\includegraphics[width=0.45\textwidth]{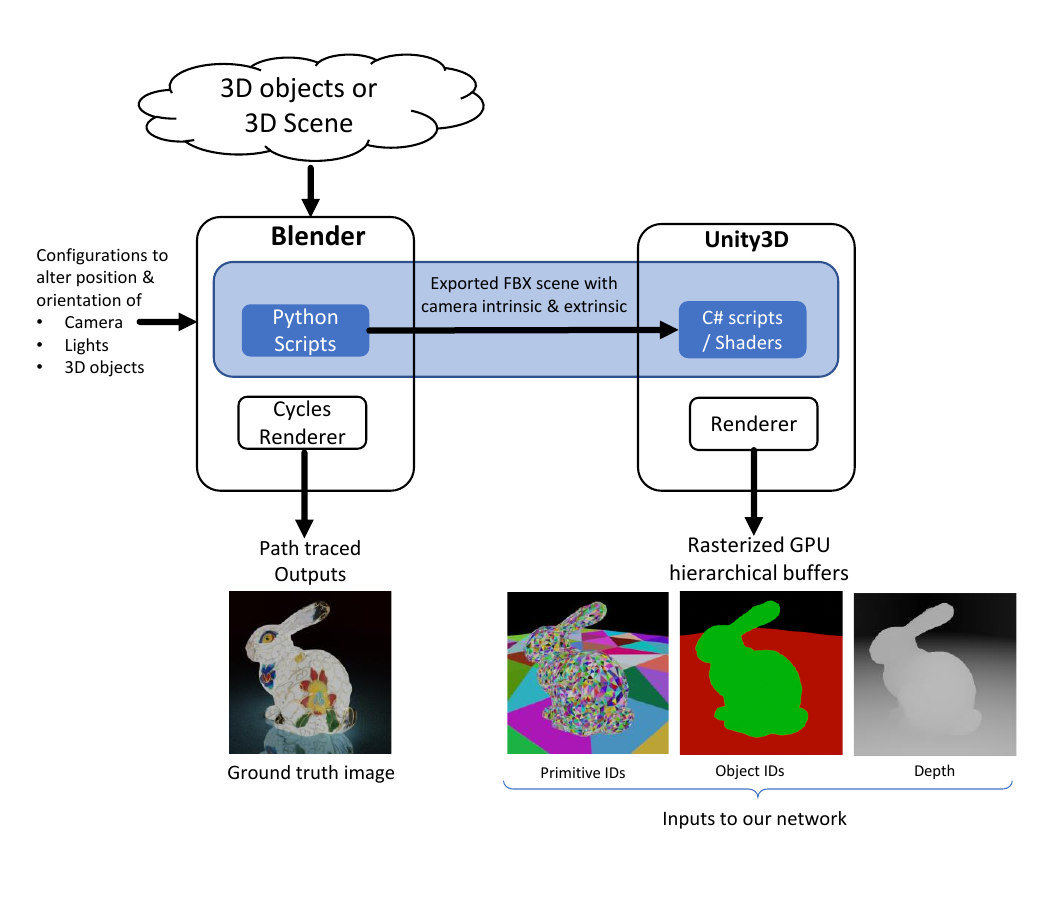}
\caption{Data collection pipeline using Blender and Unity3D.}
\label{fig:data_collection_pipeline}
\end{figure}

Figure \ref{fig:data_collection_pipeline} illustrates the two stages used to generate the dataset. The first stage simulates the workflow of a 3D artist designing the 3D models, textures, materials, and lighting for the scene. We chose Blender, an open-source 3D modeling and rendering package, for this stage. This helped us mimic a typical 3D artist's workflow and identify the minimal content a developer needs to adopt our Inferred Shading approach in a real-time rendering engine. We used Blender's Cycles engine, a physically based path tracer, to produce production-quality ground truth images. We leverage Blender's Python scripting support to move the camera and lights and change material properties in each iteration of our data collection.

The second stage is simulated using the Unity3D game engine, where we mimic a game developer's workflow after the scene is delivered by the 3D artist. We used Blender to export the scene to the FBX file format, which can be easily imported into Unity3D. We developed custom scripts and shaders to generate the inputs for the neural network (object ID, primitive ID, and depth). Each object is assigned a unique color, and each primitive within an object is also assigned a unique color value. The primitive IDs are also available in the geometry shader stage of the 3D pipeline. We used the same camera intrinsics as Blender to render the scene in Unity.

\begin{figure}[!ht]
\centering
\includegraphics[width=0.25\textwidth]{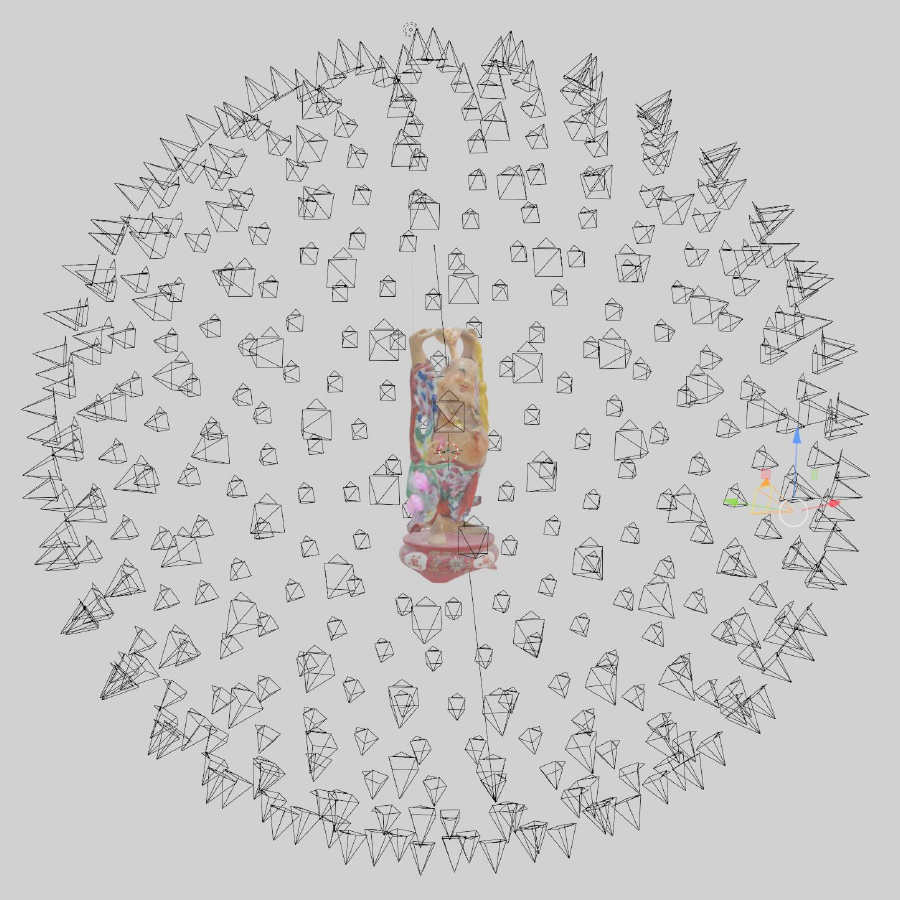}
\caption{Camera locations generated using the Fibonacci sphere algorithm.}
\label{fig:camera_locations}
\end{figure}

We used the Fibonacci sphere algorithm to evenly distribute the camera locations around the scene, as shown in Figure \ref{fig:camera_locations}. The number of evenly spaced camera locations around the sphere can be increased or decreased to generate the desired number of training images for our experiments in both Blender and Unity. We developed mappings between Blender (right-handed coordinate system) and Unity (left-handed coordinate system) to seamlessly import the scene's cameras and objects, including their positions and orientations, to generate our training dataset.

In our experiments, we chose five diverse scenes representing different levels of geometric complexity: Bunny, Bunny-Buddha \cite{Texturemontage05}, Primitive Objects, Cornell Box, and Spray Can. Using the workflow described above, we generate approximately 1200 to 2000 images per scene and divide them into training and test sets. The number of training images depends on the complexity of the scene. For example, for scenes like Bunny, Spray Can, and Cornell Box, we use about 750 to 1000 images. For complex (multi-object) scenes, we chose about 1500 images for training. We also generate test samples (views/light settings) separately that are not part of the training data. Our dataset is rendered at 512x512 resolution. Along with the primitive ID and object ID, we generate linear screen-space depth, the world-space position of each pixel, and the camera world-space position. We use the world-space position as depth in our experiments. We implement and train our network using the PyTorch framework.
\begin{figure*}[!htb]
\centering
    \centering
    \includegraphics[width=\linewidth,height=10cm]{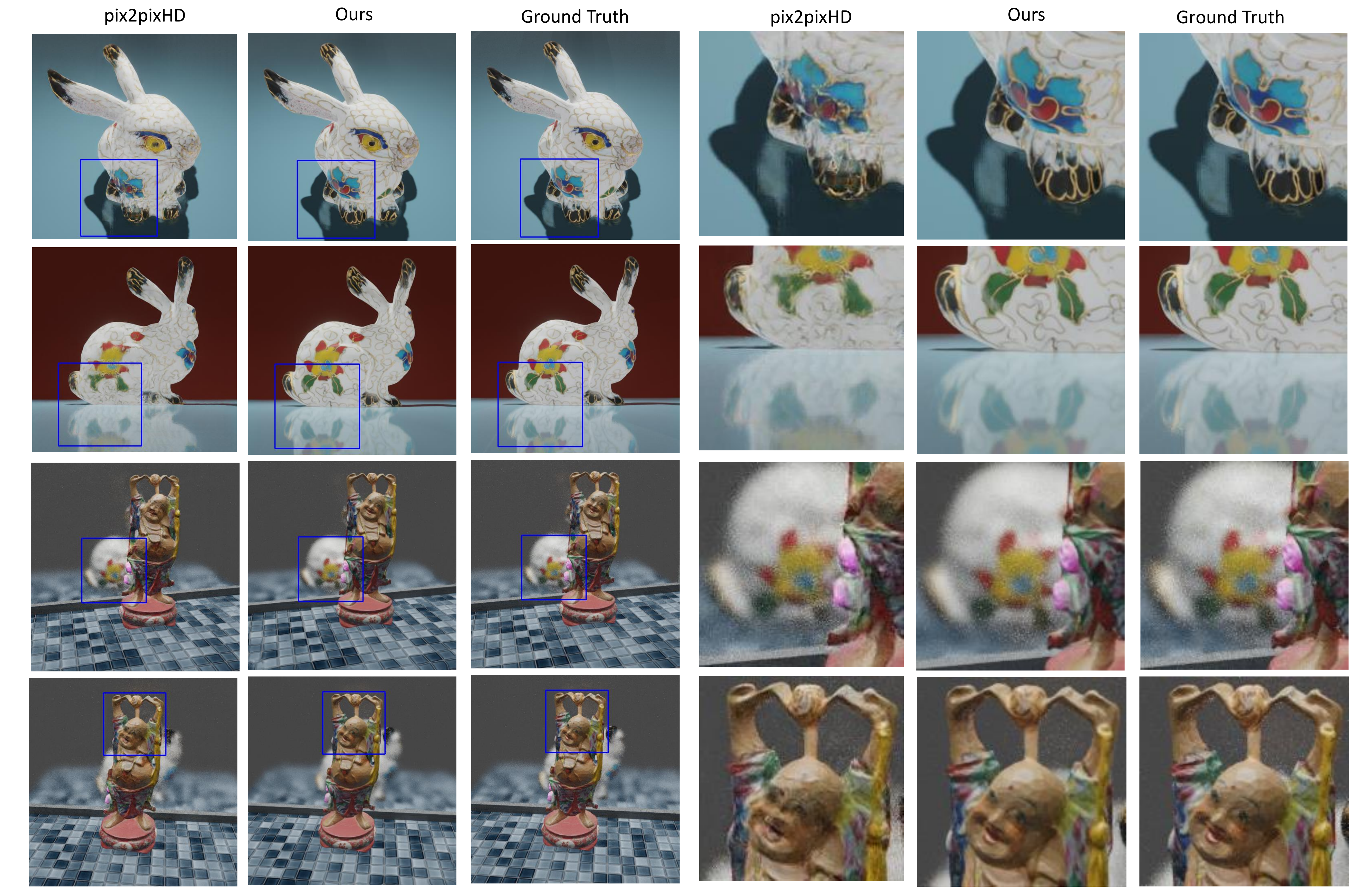}
    \includegraphics[width=\linewidth,height=10cm]{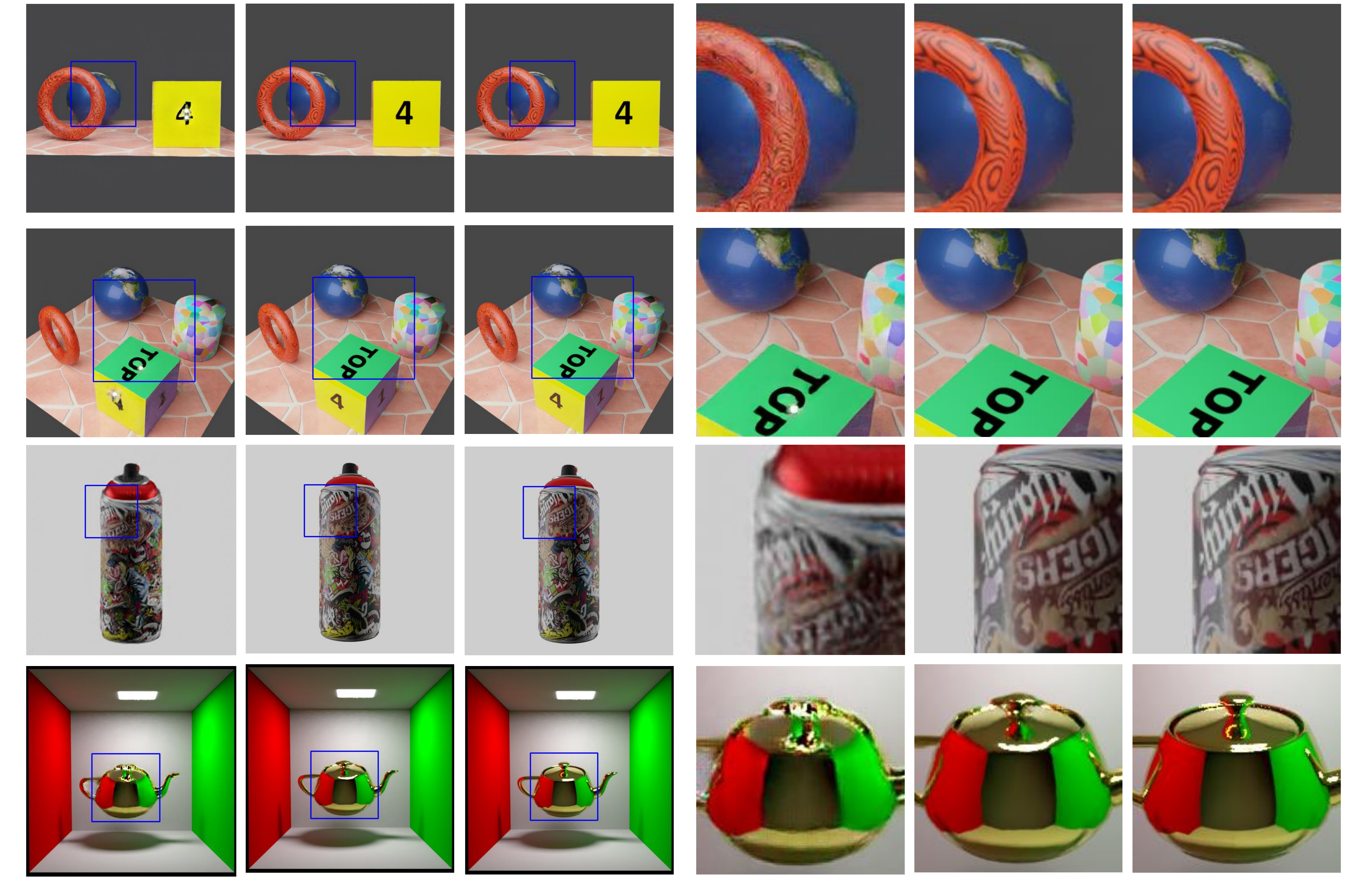}
    \caption{Inferred Shading results for different test scenes, along with outputs from pix2pixHD for the same scene, compared to ground truth. Notice the better texture synthesis of our model compared to pix2pixHD, especially around the spray can and doughnut.}
    \label{fig:comparison_results}
\end{figure*}

\begin{figure*}[!htb]
    \centering
    \includegraphics[width=\linewidth]{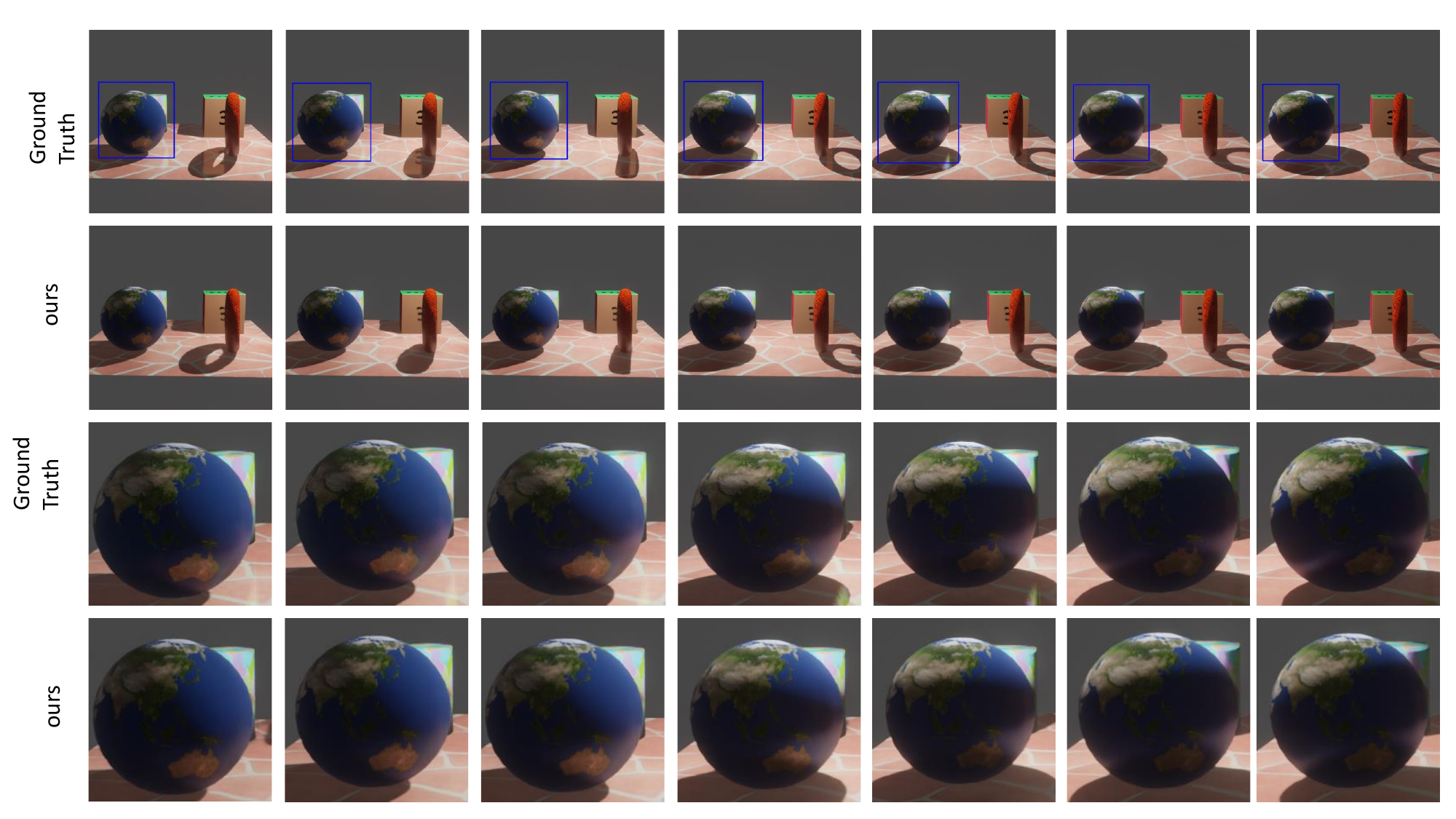}
    \caption{Dynamic light (moving from right to left) handling in Inferred Shading. Notice the movement of the shadow as well as the light-position-dependent effects on the sphere (inset).}
    \label{fig:light_results}
\end{figure*}

\begin{figure*}[!htb]
    \centering
    \includegraphics[width=\linewidth]{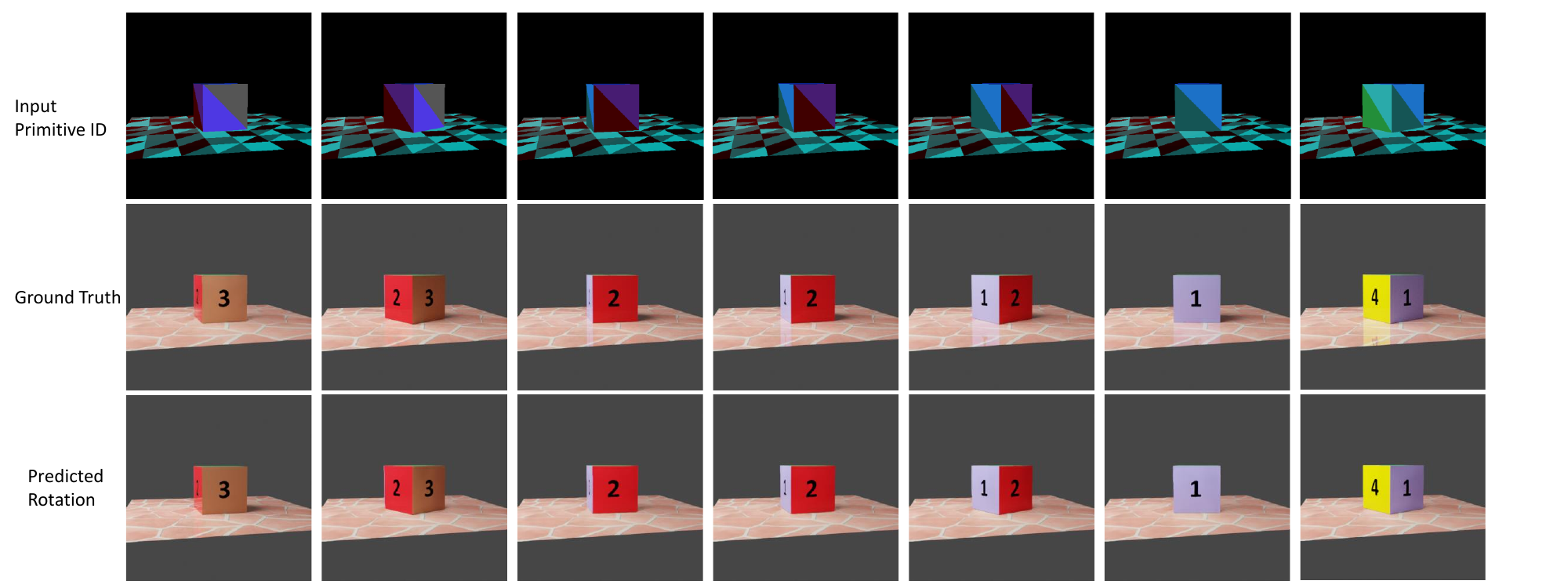}
    \caption{Inferred Shading is able to synthesize novel views for rotating objects. Here the cube is rotating around its vertical axis. The resulting changes in object and primitive IDs are used to infer the texture and lighting of the scene.}
    \label{fig:Rotation}
\end{figure*}

\subsection{Texturing and Novel View Synthesis}
Our approach resembles semantic-map-based image-to-image translation. Learning-based methods for this task were first introduced by pix2pix \cite{pix2pix2017}. To synthesize finer details, pix2pixHD \cite{wang2018pix2pixHD} proposed a conditional GAN with multi-scale discriminators that produces higher-resolution results with realistic textures. Given the similarities between our work and pix2pixHD, we chose to compare our results with outputs generated by pix2pixHD. One limitation of pix2pixHD is that it does not support a parameterized light input, which our network architecture supports.

The primary goal of our work is to synthesize texturing and lighting from an input visibility buffer, given a set of multi-view visibility buffer and target image pairs. Figure \ref{fig:comparison_results} shows a visual comparison of our results, and Table \ref{table:metricComparison} lists the PSNR, SSIM, and MSE metrics of our method and pix2pixHD compared to ground truth. Our results show sharper details across all datasets. The first row shows the level of detail our model can achieve, and the second and third rows show its ability to learn refraction and reflection. The advantage of the hierarchical primitive ID and object ID information is that it provides object orientation without requiring additional G-buffer information. Rows 1 and 2 of the results show that the primitive ID and object ID information helps our model learn the orientation of the objects' mesh triangle faces. Around the back legs of the bunny, where the orientation of the mesh triangles is very complex, our model was able to learn the detail, whereas pix2pixHD fails. This also shows that our model learns small primitives. One study we intend to perform in future work is the impact of triangle size. In our initial implementation, we found that tessellating the plane in the Primitive scene from 2 primitives to 16 primitives produced better results. Previous works such as \cite{RenderNet2018,Rematas2020} handle only a single object per scene, whereas our model can handle multiple objects.

\begin{table}[hb!]
    \centering
     \caption{\label{table:metricComparison}PSNR, SSIM, and MSE for the different test scenes (Ours/pix2pixHD) compared to ground truth}
    \begin{tabular}{|c|c|c|c|} 
        \hline
        Dataset & PSNR & SSIM & MSE \\ [0.5ex] 
        \hline\hline
        Bunny & 35.63/27.99 & 96.84/84.55 & 20.65/103.22 \\ 
        \hline
        Bunny\_Buddha & 28.80/24.98 & 80.53/70.59 & 88.45/206.21 \\
        \hline
        Primitive & 33.10/25.31 & 94.48/83.52 & 33.81/191.24 \\
        \hline
        Cornell Box & 30.25/26.14 & 97.97/90.09 & 66.84/158.04 \\
        \hline 
        Spray can & 33.91/20.048 & 98.20/78.43 & 29.90/243.03 \\
        \hline
    \end{tabular}
   
\end{table}

\subsection{Novel Lighting}
For the scene lighting experiment, the target scene is rendered under a directional light. We capture several sequences of target images under different light positions: about 10 sequences of about 200 target images each, with an angular difference of about 6 degrees between sequences. However, we use only half of the image sets for training. Our network learns the correlation between the light position and the rendered target for a given primitive ID and object ID semantic map. In the lighting experiments, the additional inputs to the Inferred Shading network are the camera world-space position and the light's 2D coordinates, i.e., the light direction vector projected onto a 2D plane. Figure \ref{fig:light_results} shows the results of our lighting method compared with ground truth. Our model was able to light the scene with a new light and produce proper shadows and illumination of the objects. The second row shows shadow effects, and the final row shows the illumination on the object changing as the light position changes. Most existing relighting works \cite{Xu2019,xu2018deep} operate on single objects, whereas our approach was able to learn lighting for multiple objects in a scene. A limitation of our work is that we do not consider global illumination or different types of lights. However, our approach opens opportunities for future work exploring lighting using primitive ID and object ID hierarchies.

\subsection{Object Rotation}

Using the primitive ID and object ID hierarchy as input to Inferred Shading has many advantages. Unlike purely image-based techniques, these IDs give a clear understanding of object orientation because they are generated directly by the 3D rasterization pipeline. This is critical for rotating objects, especially symmetric objects whose inherent 3D properties are difficult to discern with purely image-based synthesis techniques. Figure \ref{fig:Rotation} shows results where we produce output for a cube rotating around its axis. In this experiment, we trained the network with a random rotation of the cube for every view. The additional inputs to the network are the camera and pixel world-space positions. Please refer to the supplementary material for more details on this experiment.

\subsection{Performance}

Table \ref{table:performanceComparison} shows the render time in milliseconds of Blender path tracing versus our approach with visibility buffers and inference. The scenes in Blender are rendered at a 512x512 frame size, with render samples set to 1024 and viewport samples set to 32. The measurements were captured on a Titan RTX GPU. On average, we measured a performance improvement of over \textbf{200x} on the datasets used in our experiments.

\begin{table}[hb!]
    \centering
     \caption{\label{table:performanceComparison}Render time in ms using path tracing vs. the Inferred Shading approach, using Visibility Buffers (VB) and inference. We see speedups ranging from 61x on simple scenes to 391x on complex scenes.} 
    \Large 
    \resizebox{0.45\textwidth}{!}{
    \begin{tabular}{|c|c|c|c|c|c|} 
        \hline
        Dataset & Path tracing & Inference & VB & Total & Speedup\\ [0.3ex] 
        \hline
        Bunny & 27000 & 67 & 2 & 69 & 391X \\ 
        \hline
        Bunny-Buddha & 13490 & 67 & 2 & 69 & 195X  \\
        \hline
        Primitive & 11800 & 67 & 2 & 69 &  171X \\
        \hline
        Cornell Box & 13180 & 67 & 2 & 69 & 191x \\
        \hline 
        Spray can & 4200 & 67 & 2 & 69 & 61x \\
        \hline
    \end{tabular}}
\end{table}